\documentclass[aps,prc,reprint,superscriptaddress,nofootinbib,floatfix,showkeys]{revtex4-2}

\usepackage{amsmath,amssymb,bm}
\usepackage{graphicx}
\graphicspath{{./}{figures/}}
\usepackage{booktabs}
\usepackage{hyperref}
\usepackage{xcolor}
\hypersetup{hidelinks}

\begin{document}

\title{\texorpdfstring{Visualization of mixing and interference among $K$
subamplitudes in ${}^{16}\mathrm{O}+{}^{12}\mathrm{C}$ inelastic rainbow
scattering at 200 MeV}{Visualization of mixing and interference among K
subamplitudes in 16O+12C inelastic rainbow scattering at 200 MeV}}

\author{Kyoungsu Heo}
\affiliation{Department of Physics and Origin of Matter and Evolution of Galaxies (OMEG) Institute, Soongsil University, Seoul 06978, Korea}

\author{Myung-Ki Cheoun}
\affiliation{Department of Physics and Origin of Matter and Evolution of Galaxies (OMEG) Institute, Soongsil University, Seoul 06978, Korea}

\author{Nguyen Tri Toan Phuc}
\affiliation{Department of Nuclear Physics, Faculty of Physics and Engineering Physics, University of Science, Ho Chi Minh City, Vietnam}
\affiliation{Vietnam National University Ho Chi Minh City, Linh Xuan Ward, Ho Chi Minh City, Vietnam}

\author{Nguyen Hoang Phuc}
\email[Corresponding author: ]{nguyenhoangphuc@hcmut.edu.vn}
\affiliation{Faculty of Applied Science, Ho Chi Minh City University of Technology (HCMUT), 268 Ly Thuong Kiet Street, Dien Hong Ward, Ho Chi Minh City, Vietnam}
\affiliation{Vietnam National University Ho Chi Minh City, Linh Xuan Ward, Ho Chi Minh City, Vietnam}

\author{K. Hagino}
\affiliation{Department of Physics, Kyoto University, Kyoto 606-8502, Japan}
\affiliation{Institute for Liberal Arts and Sciences, Kyoto University, Kyoto 606-8501, Japan}
\affiliation{ 
RIKEN Nishina Center for Accelerator-based Science, RIKEN, Wako 351-0198, Japan
}

\date{\today}

\begin{abstract}
While a pronounced Airy structure often appears in
the angular distribution of elastic nuclear rainbow scattering of heavy-ion systems, 
the superposition of different components in a scattering amplitude can make the Airy
structure less pronounced in {\it inelastic} scattering. We here use
Fourier imaging to examine whether these components form separate peaks
or overlap with each other in the image.
For this purpose,
we decompose the coupled-channels
amplitude 
for ${}^{16}\mathrm{O}+{}^{12}\mathrm{C}(2_1^+)$
scattering at $E_{\rm lab}=200$ MeV
into components labeled by $K{\equiv}L'-L=-2,0,$ and +2, where $L$ and $L'$
are the entrance and exit orbital angular momenta, respectively. The Fourier
transform over a selected range of scattering angles maps these complex
amplitudes onto a virtual screen. We compare the intensity of the full image,
including interference among the $K$ components, with the sum of their
individual intensities. For the selected angular range, we show that
the images of the three components
overlap with each other near the main maximum of the full image. We find that the $K=0$
component leads to the largest individual intensity there, but this maximum
cannot be assigned to $K=0$ alone. Furthermore, relative to the sum of the individual
intensities, interference slightly reduces the intensity at this maximum
and produces a larger relative enhancement at a weaker secondary maximum.
In this way, Fourier imaging distinguishes the overlap of the $K$ components from
the changes in intensity caused by their interference.
\end{abstract}


\maketitle

\raggedbottom

\section{Introduction}
\label{sec:introduction}

Nuclear rainbow scattering provides a useful probe of the real part of a
nucleus-nucleus interaction because the refracted wave penetrates the inner
region of the potential \cite{BrandanSatchler1997,KhoaEtAl2007}. In elastic scattering
between two spin-zero nuclei, the far-side amplitude often shows a sequence of
Airy minima which evolves systematically with the incident energy
\cite{Fuller1975,BrinkTakigawa1977}. The situation is more complicated in
inelastic scattering. Because of the angular-momentum transfer, several exit
orbital angular momenta can lead to the same final state. The
corresponding amplitudes are added coherently and may weaken, shift, or wash
out the minima of each component.

However, Airy structures may persist in selected inelastic channels, because channel coupling modifies the refractive amplitudes and their interference \cite{MichelOhkubo2004}.
For instance,
for the ${}^{16}\mathrm{O}+{}^{12}\mathrm{C}$ system, coupled-channels studies have
identified additional Airy structures in the inelastic channel at several
incident energies~\cite{Ohkubo2017,Phuc2024}.
These studies establish that the inelastic channel is governed by refractive scattering,
which motivates an analysis of how the different components of the inelastic amplitude combine.

In this paper, we consider ${}^{16}\mathrm{O}+{}^{12}\mathrm{C}$ scattering at
$E_{\rm lab}=200$ MeV with excitation of the $2_1^+$ state in $^{12}$C at 4.44 MeV.
The experimental data for both the elastic and the
inelastic angular distributions show refractive features
\cite{Ogloblin2000,Ohkubo2014}. However, the clear Airy structure in the
elastic channel appears much weaker in the measured inelastic distribution.
To investigate the origin of this phenomenon,
Phuc
\textit{et al.} decomposed the
inelastic amplitude into $K$ subamplitudes, where $K{\equiv}L'-L$ denotes the change
of the orbital angular momentum from that of the entrance channel, $L$,
to the exit value, $L'$ \cite{Phuc2021,Phuc2024}.
 For the quadrupole excitation, $K$ takes only three values,
$K=-2,0,$ and +2. It was demonstrated that each component
shows an Airy-like pattern at a different
angle. Their coherent mixing therefore smoothens the Airy structure in the
inelastic cross sections.

In this paper, we investigate the weakening of the Airy structure in inelastic
scattering 
by applying 
the finite-angle Fourier method. This method
was introduced in Ref. \cite{HaginoYoda2024} to visualize nuclear
scattering amplitudes on a virtual screen.
It has since been used to examine near-side--far-side and
barrier-wave--internal-wave interferences in elastic scattering
\cite{HeoHagino2025}, as well as backward-angle mechanisms in elastic
${}^{16}\mathrm{O}+{}^{12}\mathrm{C}$ scattering at $E_{\rm lab}=100$ MeV
\cite{HeoEtAl2026}. These studies have shown how an image of the complex
amplitude complements the angular distribution. It is then natural
to ask how the $K$ subamplitudes in inelastic ${}^{16}\mathrm{O}+{}^{12}\mathrm{C}$ scattering
appear in an image of inelastic scattering.
In particular, it is 
interesting to investigate
whether different maxima in the image can be associated
with different values of $K$.
That is, it is not obvious
whether the three $K$
components separate into distinct structures in the image or remain coherently
superposed after the Fourier transform.
Note that the Fourier transform is linear in the amplitude. The transformed
$K$ components must therefore be added coherently, just as in the angular
distribution. The full image is not, in general, a sum of the three diagonal
images, but there are also the interference components.
A large diagonal component at a peak does not by itself show that the
peak originates from that component alone.

To investigate the role of the interference contribution,
we shall apply the Fourier imaging method to the
amplitudes obtained from a coupled-channels (CC) calculation.
We shall retain all the three $K$ components and add them coherently
for each magnetic substate. We shall then compare the coherent result
with the sum of the diagonal
intensities as well as with the three interference terms between different
$K$ components,
both before and after the transform. This will allow one to examine separately the
overlap of the diagonal images on the screen and the effect of the relative
phases of the subamplitudes.

The paper is organized as follows. In Sec.~\ref{sec:formalism}, we introduce
the decomposition of the scattering amplitude for inelastic scattering
into $K$ subamplitudes. We also introduce the Fourier imaging method.
This section also describes the inter-nuclear interaction.
Section~\ref{sec:results} presents the numerical details, angular
distributions, and corresponding Fourier images. We discuss
the physical interpretation of these results in Sec.~\ref{sec:discussion}.
We then summarize the
paper in Sec.~\ref{sec:summary}.

\section{Formalism}
\label{sec:formalism}

\subsection{\texorpdfstring{Coupled-channels and $K$ subamplitudes}{Coupled channels and K subamplitudes}}

In the standard CC approach~\cite{Tamura1965,HaginoOgataMoro2022},
the radial equation for a
channel $\gamma$ with intrinsic spin $I$, orbital angular momentum $L_\gamma$, and
total angular momentum $J$ is written as
\begin{align}
&\left\{{-}\frac{\hbar^2}{2\mu_\gamma}
\left[\frac{d^2}{dR^2}+k_\gamma^2-
\frac{L_\gamma(L_\gamma+1)}{R^2}\right]{+}V_{\gamma\gamma}^{J}(R)\right\}
\chi_{\gamma J}(R) \nonumber\\
&\hspace{2.0cm}={-}\sum_{\gamma'\ne\gamma}
V_{\gamma\gamma'}^{J}(R)\chi_{\gamma'J}(R),
\label{eq:cc}
\end{align}
where $\mu_\gamma$, $k_\gamma$, and $\chi_{\gamma J}$ denote the reduced mass,
the wave number, and the radial wave function, respectively, for the channel $\gamma$. The diagonal and
the off-diagonal matrix elements correspond to the optical and the transition
potentials, respectively.

For the ${}^{16}\mathrm{O}+{}^{12}\mathrm{C}$ system,
both the projectile and the target nuclei are in spin-zero ground states in the entrance channel, so
$J=L$. For excitations of a target state with spin $I'=2$, angular-momentum and
parity conservation permit only
\begin{equation}
L'=L+K,\qquad K=-2,0,+2.
\label{eq:kselection}
\end{equation}
Following Refs.~\cite{Phuc2021,Phuc2024}, the scattering amplitude for a magnetic substate with intrinsic spin projection $M$ is
grouped according to the change in orbital angular momentum, $K$, as
\begin{equation}
f_M(\theta,\phi)=\sum_{K=-2,0,+2}f_{MK}(\theta,\phi).
\label{eq:kdecomp}
\end{equation}
The explicit expression of the partial-wave expansion for each $K$ subamplitude is given by
\begin{align}
f_{MK}(\theta,\phi)=&\frac{\sqrt{4\pi}}{2ik_i}
\sum_L\sqrt{2L+1}
\langle (L+K)-M,2M|L0\rangle \nonumber\\
&\times e^{i(\sigma_L+\sigma'_{L+K})}
S_{L+K,L}Y_{L+K}^{-M}(\theta,\phi),
\label{eq:ksub}
\end{align}
where $k_i$ is the entrance-channel wave number, $S_{L+K,L}$ 
is the
inelastic $S$-matrix element with the phase factor $i^{L-L'}=(-i)^K$, and $\sigma_L$ and $\sigma'_{L+K}$ are the
Coulomb phase shifts in the entrance and exit channels, respectively.

The inelastic differential cross section is then computed as
\begin{align}
\sigma_{\rm coh}(\theta)
\equiv\frac{d\sigma}{d\Omega}
&=\sum_M\left|\sum_K f_{MK}(\theta)\right|^2 \nonumber\\
&=\sigma_{\rm inc}(\theta)+\sum_{K<K'}I_{KK'}(\theta),
\label{eq:cross}
\end{align}
Notice that
no additional $k_f/k_i$ factor is required in
Eq.~\eqref{eq:cross}, since 
the inelastic $S$-matrix elements already include the flux-normalization
factor $\sqrt{k_f/k_i}$. 
We evaluate the angular amplitudes at $\phi=0$ and restore their azimuthal
dependence below.
In Eq. (\ref{eq:cross}),
the diagonal sum and the interference terms between different $K$ components
are defined by
\begin{align}
\sigma_{\rm inc}(\theta)&=\sum_{M,K}|f_{MK}(\theta)|^2,
\label{eq:incoherent}\\
I_{KK'}(\theta)&=2\,\mathrm{Re}
\sum_M f_{MK}(\theta)f_{MK'}^*(\theta), 
\label{eq:pair}
\end{align}
respectively.
Here $\sigma_{\rm coh}$ is the physical inelastic differential cross
section: the $K$  subamplitudes are summed coherently for each $M$ before the
unobserved magnetic substates are summed. In contrast, $\sigma_{\rm inc}$
retains only the diagonal $K$ intensities and omits interference among
different $K$ values. Notice that it is introduced as a reference quantity
and should not be regarded as
a cross section for the independent reaction channels.
Notice also that each of the interference terms $I_{KK'}$ may
be either positive or negative.

\begin{table}[tb]
\caption{Input parameters for the CC calculation, rounded for display.
The optical-potential parameters are from the refit to the experimental data at 200 MeV.}
\label{tab:input}
\begin{ruledtabular}
\setlength{\tabcolsep}{1.5pt}
\begin{tabular}{lc}
Input parameter & Value\\
\hline
$E_{\rm lab}$ & $200$ MeV\\
Excited state & ${}^{12}\mathrm{C}(2_1^+)$, $4.44$ MeV\\
Common real nuclear factor $N_R$ & $0.932$\\
Imaginary depths $W_V^{\rm en}/W_V^{\rm ex}$ & $13.50/18.00$ MeV\\
Imaginary geometry $(R_V,a_V)$ & $(\,6.00~\mathrm{fm},0.544~\mathrm{fm})$\\
Imaginary deformation length $\delta_W$ & $1.605$ fm\\
\end{tabular}
\end{ruledtabular}
\end{table}

For our application to the $^{16}$O+$^{12}$C system,
we include excitation to the first 2$^+$ state at 4.44 MeV in $^{12}$C in the CC model, while 
$^{16}$O is assumed to be inert.
For each total angular momentum $J$, we include all the allowed orbital
angular momenta
$L_\gamma$ for each combination of the intrinsic states of $^{16}$O and $^{12}$C.
We employ the folding model of Ref.~\cite{Phuc2024} with the interaction
parameters from a refit to the elastic angular distribution at
$E_{\rm lab}=200$ MeV. 
To this end, we calculate
the real part of the potentials using 
the density-dependent CDM3Y3
interaction \cite{SatchlerLove1979,KhoaSatchler2000,KhoaEtAl2016}. 
For the ground-state densities of ${}^{16}\mathrm{O}$ and ${}^{12}\mathrm{C}$, we use
Fermi distributions as in Ref.~\cite{Phuc2024}. 
For the transition form
factor, we use the transition density of ${}^{12}\mathrm{C}$ 
from the resonating group method (RGM)
\cite{Kamimura1981}.
To fit the experimental angular distributions,
we multiply $V_{\rm fold}(R)$ by the dimensionless normalization factor $N_R$, so that
$V_N(R)=N_RV_{\rm fold}(R)$,
where $V_{\rm fold}(R)$ is the unscaled folding potential. 
We multiply the real part of the nuclear transition form factor by the same factor
for the transition $0_1^+\leftrightarrow2_1^+$.
We also include the real nuclear and the Coulomb $2_1^+\to2_1^+$
reorientation couplings. These form factors use the densities from the same
resonating-group method, with the
nuclear term obtained with the CDM3Y3 interaction including the
rearrangement term \cite{KhoaEtAl2016}.
For the peak properties and lens scans, we use the common normalization
$N_R=0.932$ for the real diagonal, transition, and reorientation potentials
(Table~\ref{tab:input}).
We use the Woods--Saxon form for the absorptive potentials in the
entrance- and exit-channels, that is, 
$W^{\rm en/ex}(R)=W_V^{\rm en/ex}/[1+\exp((R-R_V)/a_V)]$.
Here $W_V$ is the depth parameter, 
and we use the same values of the radius and the diffuseness parameters,
 $R_V$ and $a_V$, both for the entrance channel and the exit channel.
Notice that the exit-channel depth, $W_V^{\rm ex}$, determines the diagonal absorption
in the excited channel.
We take the radial form factor for the imaginary transition potential as
$i\delta_W[dW^{\rm en}(R)/dR]/\sqrt{4\pi}$, using the
Woods--Saxon function for the entrance channel.
Table~\ref{tab:input} summarizes the values for each of the parameters which we use in this paper.

\subsection{Fourier image}

Let us next consider the Fourier image of the scattering amplitudes. To create the image, we follow  Refs.~\,\cite{HaginoYoda2024,HeoHagino2025,HeoEtAl2026} and introduce a rectangular
lens centered at $(\theta_0,\phi_0)$, where $\theta$ and $\phi$ denote
the polar and azimuthal angles in the center-of-mass frame, respectively. 
We define the image amplitude for each $K$ component as
\begin{align}
\Psi_{MK}(X,Y)=&
\frac{1}{4\Delta\theta\Delta\phi}
\int_{\theta_0-\Delta\theta}^{\theta_0+\Delta\theta}d\theta\,\int_{\phi_0-\Delta\phi}^{\phi_0+\Delta\phi}d\phi\,\nonumber\\
&\times e^{ik_f[(\theta-\theta_0)X+(\phi-\phi_0)Y]}
f_{MK}(\theta,\phi),
\label{eq:image}
\end{align}
where $k_f$ is the exit-channel wave number. Eq.~\eqref{eq:image}
is the Fourier transform of the scattering amplitude $f_{MK}(\theta,\phi)$ in the local angular coordinates
$(\theta-\theta_0,\phi-\phi_0)$, with measure $d\theta\,d\phi$.
Consequently, no solid-angle Jacobian $\sin\theta$ enters in this
definition (see Appendix A of Ref. \cite{HaginoYoda2024} for the derivation).
In Eq. (\ref{eq:image}),
$\Delta\theta$ and $\Delta\phi$ are the polar and the azimuthal
half-apertures, respectively. They are half the full angular widths and specify how far the lens extends on either side of $\theta_0$ and $\phi_0$.
Notice that Eq.~\eqref{eq:image} coherently superposes the scattering amplitude over
this angular window and maps it onto a virtual image plane.

The finite aperture controls the image resolution. 
For instance, the azimuthal integral in Eq.~\eqref{eq:image} can be evaluated as
\begin{equation}
2\Delta\phi\,
\frac{\sin[(k_fY-M)\Delta\phi]}
{(k_fY-M)\Delta\phi}, 
\label{eq:phi-integral}
\end{equation}
given that Eq.~\eqref{eq:ksub} contains $Y_{L+K}^{-M}(\theta,\phi)$, and thus $f_{MK}(\theta,\phi)$ can be expressed as
\begin{equation}
f_{MK}(\theta,\phi)=f_{MK}(\theta,\phi_0)
e^{-iM(\phi-\phi_0)}.
\label{eq:azimuth}
\end{equation}
A narrower angular window
broadens the  main diffraction peak, while a wider window improves the
resolution set by the angular aperture. Thus, the image coordinates $X$ and $Y$
should be interpreted as lens-dependent screen coordinates rather than as
unique reaction radii.
Following Ref.~\cite{HeoHagino2025}, we  choose
$\theta_0=\,62^\circ$ and $\Delta\theta=\Delta\phi=8^\circ$ for the reference
lens. The dependence on the lens center and on the polar and the azimuthal
half-apertures is examined in Appendix~\ref{app:aperture}.
In all the numerical calculations shown in this paper, we set $\phi_0=0$.
This choice entails no loss of generality: changing $\phi_0$ multiplies all
the $K$ components for a given $M$ by the same phase, which cancels in
Eqs.~\eqref{eq:imagecoh}--\eqref{eq:imagepair} below.
For the angle $\theta$,
we choose the interval
$\,\allowbreak54^\circ\leq\theta\leq70^\circ$ because the three diagonal $K$ terms vary
appreciably and the total interference term
$\sum_{K<K'}I_{KK'}(\theta)$ changes its sign in this region.

Equation (\ref{eq:phi-integral})
sets the characteristic width of the image in the $Y$
direction. The weak bands repeated at larger $|Y|$ arise from diffraction
due to the finite azimuthal aperture. 
We linearly interpolate the real and imaginary
parts of the stored amplitudes onto 241 equally
spaced polar-angle points, including both aperture endpoints, and evaluate
the polar integral in Eq. (\ref{eq:image}) with the trapezoidal rule. The azimuthal integral is
evaluated analytically using Eq.~\eqref{eq:phi-integral}. The screen covers
$-15\leq X,Y\leq15$ fm with $\Delta X=0.05$ fm and $\Delta Y=0.10$ fm.
The $Y=0$ profiles use the same $X$ interval and spacing.

With the decomposition given by Eq. (\ref{eq:kdecomp}),
the coherent and incoherent image intensities read
\begin{align}
\mathcal{I}_{\rm coh}(X,Y)&=\sum_M
\left|\sum_K\Psi_{MK}(X,Y)\right|^2,
\label{eq:imagecoh}\\
\mathcal{I}_{\rm inc}(X,Y)&=\sum_{M,K}|\Psi_{MK}(X,Y)|^2, 
\label{eq:imageinc}
\end{align}
respectively.
We also define the diagonal $K$ image and the
 interference term between two $K$ components by
\begin{align}
\mathcal{I}_{K}(X,Y)&=\sum_M|\Psi_{MK}(X,Y)|^2,
\label{eq:imagediag}\\
\mathcal{I}_{KK'}(X,Y)&=2\,\mathrm{Re}
\sum_M\Psi_{MK}(X,Y)\Psi_{MK'}^*(X,Y), 
\label{eq:imagepair}
\end{align}
respectively.

To characterize the diagonal contributions at each position on the screen, we define
the following quantities,
\begin{eqnarray}
D_{\max}&=&\max_K D_K, \\
N_{\rm eff}&=&\left(\sum_KD_K^2\right)^{-1}, 
\label{eq:mixture}
\end{eqnarray}
with $D_K\equiv{\cal I}_K/{\cal I}_{\rm inc}$.
Here, $D_{\max}$ is the largest diagonal fraction and 
$N_{\rm eff}$ is the effective number of diagonal components contributing at a given
position $(X,Y)$ on the screen.
For a single diagonal component, these are given by $D_{\max}=1$ and $N_{\rm eff}=1$, respectively.
On the other hand, for three
equal diagonal fractions, they are $D_{\max}=1/3$ and $N_{\rm eff}=3$, respectively. 
Notice that
the diagonal terms are not
separately observable, and $D_K$ should not be interpreted as a probability.
Because of this, the reference lens with $\theta_0=\,62^\circ$ and $\Delta\theta=\Delta\phi=8^\circ$
does not correspond to the maximum of
$D_{\max}$.

While $\mathcal{I}_{\rm K}(X,Y)$ describes the diagonal
composition at each screen position, the interference terms $\mathcal{I}_{KK'}(X,Y)$ quantify interference between
the components. The 
coordinate $X$ can be related semiclassically to an impact parameter in
elastic-scattering images for a specified lens and phase convention
\cite{HeoHagino2025}. The present inelastic image, however, coherently combines
several $L\to L+K$ transitions 
for each magnetic substate, and the corresponding intensities are then
summed over the unobserved substates. We therefore regard
$X$ and $Y$ as lens-dependent screen coordinates rather than assigning them a
unique impact parameter or reaction radius.

\section{Results}\label{sec:results}

\subsection{Numerical details}\label{sec:numerical}

Let us now solve the coupled-channels equations numerically and discuss
the Airy structure in the inelastic cross sections.
In contrast to the isocentrifugal approximation used
in CCFULL~\cite{Hagino1999}, where the channels share a common centrifugal term,
in this paper we treat the angular-momentum coupling exactly as required for
the $K$ decomposition and
use a different centrifugal term for each allowed orbital angular momentum. 
We take the radial mesh of $\Delta r=0.005$ fm, the matching radius of
$R_{\max}=18$ fm, and $J_{\max}=180$. Beyond 
$r=R_{\max}$,
we set the nuclear and transition potentials to be zero
and retain only the diagonal Coulomb monopole potential.
Beyond this radius, the radial wave functions are matched to the Coulomb
scattering solutions. 
We have confirmed that the largest
relative change in the inelastic differential cross section was about $0.01\%$
over the angular range $54^\circ$--$70^\circ$ when we reduced the radial step from $0.01$ to $0.005$ fm.
We evaluate
the $M$- and $K$-resolved scattering amplitudes from the $S$ matrix in $0.05^\circ$
steps for the Fourier transform. 

\begin{figure*}[htb]
\includegraphics[width=0.94\textwidth]{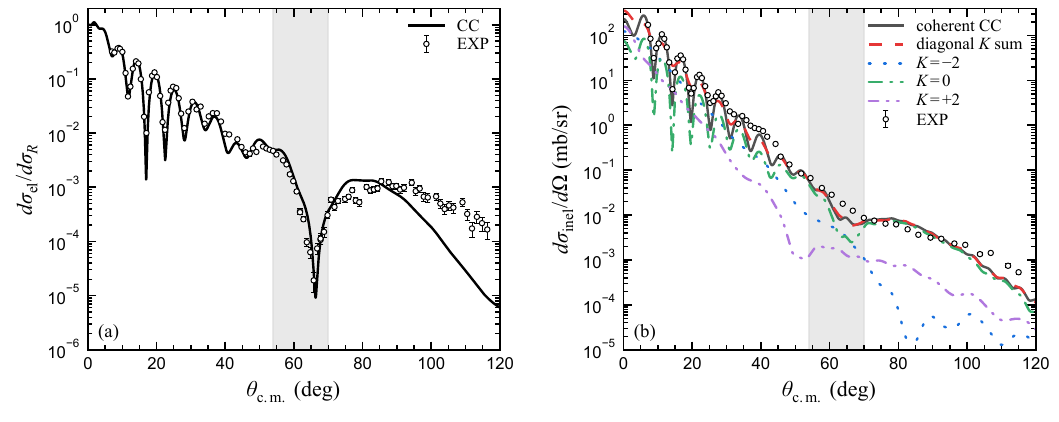}
\caption{Elastic and inelastic angular distributions for
${}^{16}\mathrm{O}+{}^{12}\mathrm{C}$ at $E_{\rm lab}=200$ MeV.
The left panel (a) shows elastic angular distribution relative to the Rutherford cross section.
Here, the solid curve labeled ``CC'' is the calculated elastic
result obtained with the coupled-channels (CC) method.
The experimental data labeled ``EXP''  are taken from Ref.~\cite{Ogloblin2000}.
The right panel (b) shows
inelastic angular distribution for the
${}^{12}\mathrm{C}(2_1^+)$ channel.
The solid curve labeled ``coherent CC'' shows the result of the coupled-channels
calculations.
The dashed
curve labeled ``diagonal $K$ sum''
shows the contribution of the diagonal cross sections for the $K$-decomposition,
for which the curves labeled $K=-2,0$, and +2 show the individual contribution.
The experimental data are taken from Ref.~\cite{Ohkubo2014}.
The shaded interval, $54^\circ\leq\theta\leq70^\circ$, is the reference
angular window used for the Fourier imaging in Sec. \ref{sec:image}.
}
\label{fig:angular}
\end{figure*}

We have first verified that summing the $K$ subamplitudes reproduces the
undecomposed CC amplitude. 
Using $\Delta r=0.05$ fm, we have confirmed that
the elastic and 
inelastic angular distributions from $5^\circ$ to $140^\circ$ obtained with $J_{\max}=160$ agree 
to the output precision with those for $J_{\max}=180$.
For the reference lens, we have carried out several calculations for the image
with either 121 or 481 polar integration points,
and with the amplitude spacings of either $0.10^\circ$ or $0.20^\circ$,
varying one setting
at a time, all with
$\Delta r=0.01$ fm. 
We have also evaluated the amplitudes directly from the $S$ matrix
with the 241 integration points. Across these tests the largest change in
the coherent image was less than $0.16\%$ of the maximum of the reference image.
At the main maximum, as well as at the secondary maximum
at positive $X$,
the absolute change in
$\mathcal I_{\rm coh}/\mathcal I_{\rm inc}$ was less than
$1.8\times10^{-4}$. 
 
\subsection{Angular distributions}
\label{sec:angular}

Figure~\ref{fig:angular}(a) compares the calculated elastic  differential cross section with
the experimental data. The calculation shows the overall
oscillatory pattern and reproduces the data well, even though
differences remain at backward angles. 

The present CC calculation omits $\alpha$ transfer and other reaction channels. 
However, we notice that Ref.~\cite{Phuc2024} reports that
the elastic rainbow structure is no longer affected by $\alpha$ transfer at
$E_{\rm lab}=200$ and $260$ MeV, 
even though direct and
indirect $\alpha$ transfer plays a significantly important role at lower energies \cite{PhucTransfer2018,PhucTransfer2021}.
We therefore do not assign the remaining
differences from the data to a specific omitted channel. We use the
calculated amplitude for the decomposition below, keeping in mind this
limitation of the present CC model.

The inelastic angular distribution is shown in Fig.~\ref{fig:angular}(b). The
calculation shows a refractive oscillatory pattern and  an overall decrease in
the cross section.
Although the CC calculation does not quantitatively reproduce every measured
point, it still provides the refractive CC amplitude examined below.
The images shown in the next subsection
represent this calculated amplitude rather than an
experimentally reconstructed complex amplitude.

The curves labeled $K=-2,0,$ and +2 in Fig.~\ref{fig:angular}(b) show the
individual diagonal contributions in $\sigma_{\rm inc}$ (see Eq. (\ref{eq:cross})).
The $K=0$ component has deep minima, while the $K=\pm2$ components fill
or shift these structures. None of the three components alone reproduces the
full angular distribution. This is the $K$ mixing discussed in
Refs.~\cite{Phuc2021,Phuc2024}.
The dashed curve labeled ``diagonal $K$ sum''
is the sum of the three diagonal cross sections, that is,
$\sigma_{\rm inc}$ in Eq. (\ref{eq:cross}).
Its difference from the solid
curve labeled ``coherent CC''
arises solely from interference between amplitudes leading to the same final
state (see Eq. (\ref{eq:cross})).
Since the two lines cross each other several times, the interference changes from
constructive to destructive as a function of the scattering angle. Because of this, the interference
term cannot
be represented by a simple constant normalization factor.

\begin{figure}[htb]
\includegraphics[width=\columnwidth]{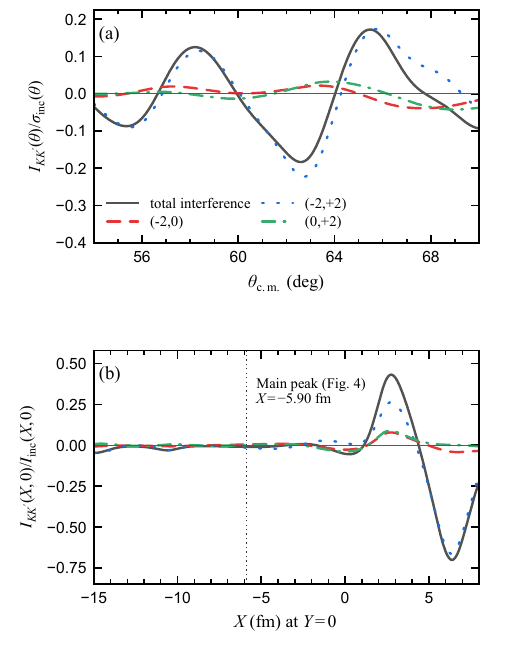}%
\caption{
 Interference terms among the $K$ components for
${}^{16}\mathrm{O}+{}^{12}\mathrm{C}(2_1^+)$ inelastic scattering at
$E_{\rm lab}=200$ MeV. 
The upper panel shows the interference terms in the angular distributions
divided by $\sigma_{\rm inc}$, while the lower panel shows 
the corresponding interference terms in the image along $Y=0$, divided by
$\mathcal{I}_{\rm inc}$. The Fourier images are evaluated with
the rectangular lens with
$\theta_0=\,62^\circ$ and $\Delta\theta=\Delta\phi=8^\circ$, 
and thus the image amplitude at each $X$ receives contributions from the full
angular interval shown in panel (a).
The vertical dotted line in panel (b) marks the position of the main
maximum of the coherent image shown in Fig.~\ref{fig:image-y0}, that is,
$X=\,\allowbreak-5.90$ fm.
In each panel, the solid curve denotes the sum of the three interference terms, and
the same line style identifies a given pair $(K,K')$ of $K$ values.
}
\label{fig:angular-pairs}
\end{figure}

Fig.~\ref{fig:angular-pairs} (a) compares the interference terms among different
$K$ components.  
The figure shows, at each angle in the lens interval, the fractional
change in the angular cross section caused by each interference term, 
$I_{KK'}/\sigma_{\rm inc}$, where $\sigma_{\rm inc}$ and $I_{KK'}$ are
defined by Eqs. (\ref{eq:incoherent}) and (\ref{eq:pair}), respectively.
The solid curve labeled ``total interference'' is the sum of the three
 interference terms and therefore satisfies
\begin{equation}
\frac{\sum_{K<K'}I_{KK'}(\theta)}{\sigma_{\rm inc}(\theta)}
=\frac{\sigma_{\rm coh}(\theta)}{\sigma_{\rm inc}(\theta)}-1.
\label{eq:angular-relative-interference}
\end{equation}
Its sign and magnitude provide the local fractional change caused by the interference:
positive values indicate constructive interference, while negative values indicate destructive interference.
Among individual contributions,
the interference term between the $K=-2$ and the $K=+2$ components
produces the largest oscillation
over most of the intervals of $\theta_{\rm c.m.}$,
although the other two terms are also not negligible and locally
important.

\subsection{Interference in the image space}
\label{sec:image}


\begin{figure}[t]
\centering
\setlength{\abovecaptionskip}{3pt}
\includegraphics[width=\columnwidth]{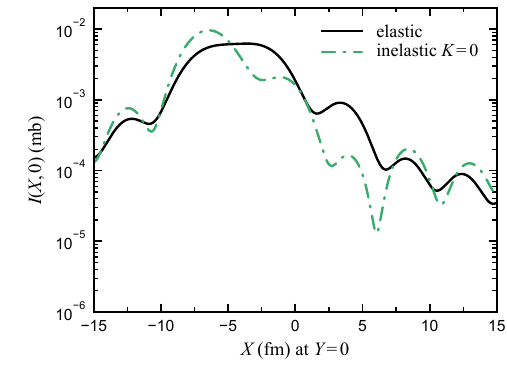}
\caption{The full elastic and the inelastic $K=0$ Fourier-image intensities along
$Y=0$ from the same CC calculation at $E_{\rm lab}=200$ MeV.
Both use the
reference lens with $\theta_0=62^\circ$ and
$\Delta\theta=\Delta\phi=8^\circ$, with their respective wave numbers.
}
\label{fig:elastic-image}
\end{figure}

We next consider the Fourier images of the complex scattering amplitudes used to calculate the angular distributions in the previous subsection. 
Figure~\ref{fig:angular} and Fig.~7(b) of Ref.~\cite{Phuc2024}
indicate that the elastic and inelastic
$K=0$ angular cross sections at $E_{\rm lab}=200$ MeV show similar
Airy structures to each other, even though the Airy structure is weakened in inelastic 
scattering.
Fig.~\ref{fig:elastic-image} examines the corresponding
Fourier images with a common reference lens, that is,
$\theta_0=62^\circ$ and $\Delta\theta=\Delta\phi=8^\circ$.
We use the entrance-channel wave number for the elastic amplitude and the
exit-channel wave number for the inelastic amplitude. The normalization in
Eq.~\eqref{eq:image} is applied to both the channels.
 The elastic and inelastic $K=0$ profiles peak at $X=-3.65$ and $-6.45$ fm, respectively. The finite-angle transform depends on the complex
amplitudes throughout the lens interval, and a resemblance of the angular
intensities does not imply identical images.

\begin{figure}[tb]
\centering
\setlength{\abovecaptionskip}{3pt}
\includegraphics[width=0.5\textwidth]{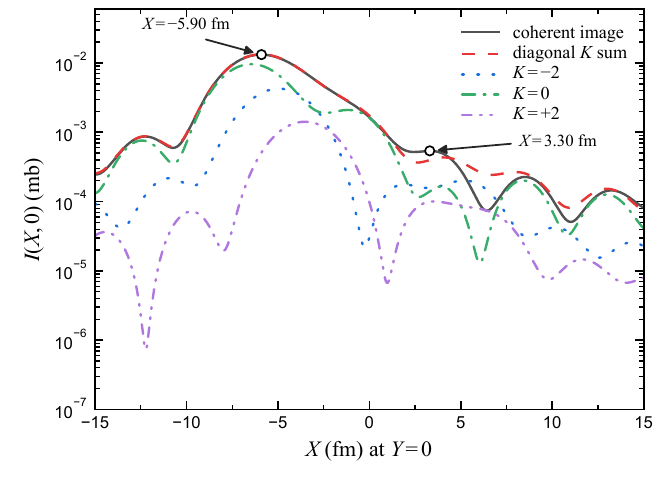}
\caption{The Fourier-image intensities along $Y=0$ for
${}^{16}\mathrm{O}+{}^{12}\mathrm{C}(2_1^+)$ inelastic scattering at
$E_{\rm lab}=200$ MeV, obtained from the CC scattering amplitude. The
reference rectangular lens is employed with $\theta_0=\,62^\circ$ and
$\Delta\theta=\Delta\phi=8^\circ$.
The curve labeled ``coherent image'' is the coherent intensity, ${\cal I}_{\rm coh}$.
The
curve labeled ``diagonal $K$ sum''
is the sum of the three diagonal
intensities, ${\cal I}_{\rm inc}$, while the curves labeled $K=-2,0,+2$ show
the individual diagonal
images. The open circles mark the main maximum and the secondary maximum at positive $X$
of the coherent image.
}
\label{fig:image-y0}
\end{figure}

Fig.~\ref{fig:image-y0} shows a more detailed analysis for the Fourier image of inelastic scattering.
The curve labeled ``coherent image'' is the coherent intensity, ${\cal I}_{\rm coh}$, defined by Eq. (\ref{eq:imagecoh}).
The
curve labeled ``diagonal $K$ sum''
contains only the diagonal intensities, ${\cal I}_{\rm inc}$, as defined by Eq. (\ref{eq:imageinc}),
and the curves labeled $K=-2,0$, and +2 show its individual decomposition, ${\cal I}_K$.
The main maximum of the full coherent image is located at $X=\,\allowbreak-5.90$ fm. At this
position, the ratio of ${\cal I}_K$ to ${\cal I}_{\rm inc}$ is
$(D_{-2},D_0,D_{+2})=\,\allowbreak(0.277,0.685,0.039)$, with
$D_{\max}=\,0.685$ and $N_{\rm eff}=\,1.83$ (see Eq. (\ref{eq:mixture})).
One can see that
the diagonal intensity with $K=0$ is the
largest, but all the three transformed scattering amplitudes overlap there.
For the reference rectangular lens, the coherent intensity at this position
is about $1\%$ below the diagonal sum. 

Having identified the main maximum of the coherent image in
Fig.~\ref{fig:image-y0}, we now examine how interference changes the
image intensity along $Y=0$.
The interference terms, $\mathcal{I}_{KK'}$, divided by
$\mathcal{I}_{\rm inc}$ are shown in Fig.~\ref{fig:angular-pairs} (b).
The solid curve represents
$\mathcal{I}_{\rm coh}/\mathcal{I}_{\rm inc}-1$, which is small and negative
at the main maximum of the coherent image, located at $(X,Y)=(-5.90,0)$ fm.
This ratio provides the relative change from the diagonal sum due to
interference at each position along $Y=0$. 
The notation $(K,K')$ labels the interference term between the components
with these two $K$ values. 
As in the cross sections shown in Fig.~\ref{fig:angular-pairs} (a),
the interference term between the $K=-2$ and the $K=+2$ components
provides the largest contribution to this reduction. 
At $(X,Y)=(-5.90,0)$ fm, the $(-2,0)$, $(-2,+2)$, and $(0,+2)$ contributions are approximately
$+0.419\%$, $-1.469\%$, and $+0.016\%$ of the local diagonal sum,
respectively, giving a net correction of about $-1.03\%$.
Thus, the individual interference terms partially cancel to give a small
net correction. Notice that this correction alone does not explain the reduced Airy structure,
because one has to consider separately the diagonal $K$ contributions as well.
At this same position, the $K=0$ diagonal intensity obtained from the
full CC amplitude is about $31\%$ smaller than the full coherent intensity.
It is therefore not possible to attribute the
main maximum to the $K=0$ component alone.


We mention that
these image terms are obtained after transforming the complex $K$ amplitudes.
They are thus not Fourier transforms of the angular interference terms shown in Panel (a), since
an interference term in the image contains a double angular integral.
Panel (a) displays how interference varies with scattering angles,
whereas panel (b) displays how the transformed amplitudes interfere on the
screen. The image amplitude at each $X$ combines contributions of scattering amplitudes
from the full lens interval,
$54^\circ$--$70^\circ$. The angular terms in panel (a) show the
phase-dependent combination of the same $K$ amplitudes before transformation.
Their sign at a single angle therefore cannot be used to explain the more
pronounced relative interference at positive $X$.

\begin{figure}[t]
\includegraphics[width=0.5\textwidth]{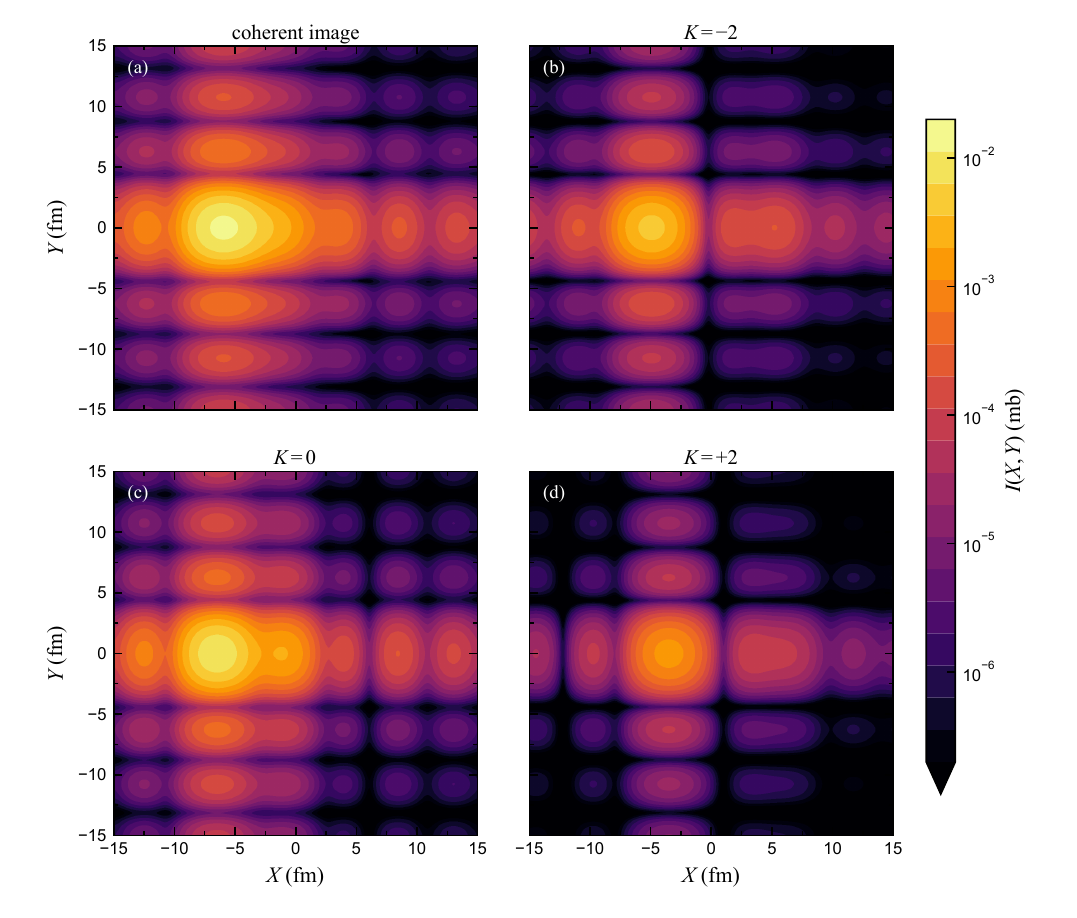}
\caption{
Same as Fig. \ref{fig:image-y0}, but on the two-dimensional $(X,Y)$ plane.
The panel (a) shows the full coherent image, Eq.~\eqref{eq:imagecoh}, while the panels (b)--(d) show
the 
diagonal images, Eq. \eqref{eq:imagediag}, for $K=-2,0$, and +2, respectively.
All the panels use the same logarithmic color scale.
 }
\label{fig:image}
\end{figure}

Figure~\ref{fig:image} shows the full images on the two-dimensional screen. Panel
(a) shows the full coherent image, while the panels (b)--(d) show the diagonal images
for $K=-2,0$, and +2, respectively.
All the panels use the same logarithmic color scale.
All of the three diagonal $K$ images have substantial strength in a similar region, and thus
the Fourier transform does not separate the three $L\to L+K$
components into different positions on the screen.
The bands repeated at large $|Y|$
arise from the finite azimuthal width in Eq.~\eqref{eq:phi-integral} and are
not interpreted here as separate reaction structures.

Notice that the spatial overlap of the different $K$ components
should be distinguished from the change in intensity due to interference.
That is,
the small reduction at the main maximum 
in Fig.~\ref{fig:image-y0}
does not imply weak spatial
overlap. The negative interference term between the $K=-2$ and the $K=+2$ components
is partly
offset by the other two positive terms. Away from the maximum, the balance among the
 interference terms varies with position, and the relative phases modify the peak heights and minimum depths, thereby redistributing the image intensity.
At the secondary maximum at $(X,Y)=(3.30,0)$ fm,
the coherent intensity is about $35\%$ larger than the local diagonal sum.
All the three interference terms are positive there. This is a relative enhancement
of a weaker feature: its coherent intensity is about $4.1\%$ of that at
the main maximum.

\begin{figure*}[htb]
\centering
\includegraphics[width=\textwidth]{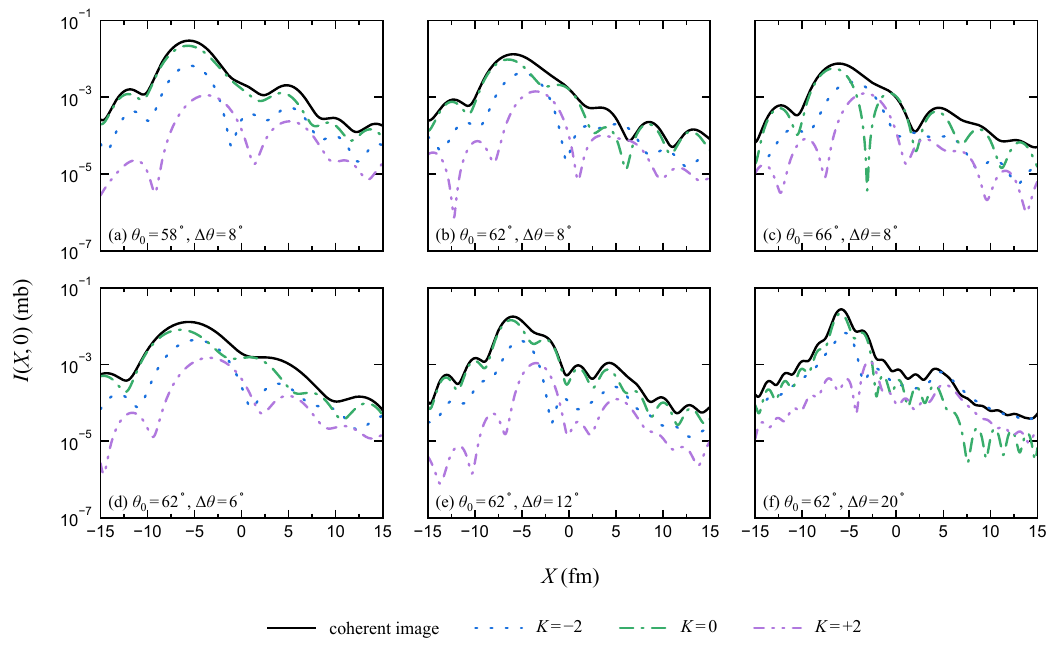}
\caption{Similar to
Fig.~\ref{fig:image-y0}, but for different lens centers and polar
half-apertures. The diagonal $K$ sum is omitted here.
The same CC amplitudes including reorientation
are used. 
Panels (a)--(c) show the results obtained by varying $\theta_0=\,\allowbreak 58^\circ,62^\circ$, and $66^\circ$, respectively, with
$\Delta\theta=\Delta\phi=8^\circ$, while panels (d)--(f)
show the results obtained by varying
$\Delta\theta=6^\circ,12^\circ$, and 20$^\circ$, respectively, with $\theta_0=\,62^\circ$ and
$\Delta\phi=8^\circ$.
The black solid curves show the coherent intensity, while the blue dotted,
the green dash-dotted, and the purple dash-dot-dotted curves denote the diagonal
$K=-2,0$, and +2 intensities, respectively. }
\label{fig:aperture-profiles}
\end{figure*}

Figure~\ref{fig:aperture-profiles} shows how the coherent and the diagonal
$K$ profiles change when the lens center or the polar half-aperture is
varied. 
All of these profiles use the same reaction amplitudes without refitting.
In panels (a)--(c),  the angular region sampled by the transform is altered
at a fixed aperture. 
One can see that
the positions and the relative heights of the maxima for each component
change with the lens center, while the profiles for each component continue
to overlap. On the other hand, in panels (d)--(f) the polar aperture is widened at a fixed center,
revealing additional oscillations as the image resolution improves. 
The maximum of the coherent profile and those for the individual component respond
differently to these changes. Thus, the largest individual contribution at
the maximum of the coherent profile and the spatial separation of the peaks of each component
describe different aspects of the image. The corresponding local fractions
and measures of the peak overlap are given in Appendix~\ref{app:aperture}.
We mention that the dependence of image resolution
on the lens width was also examined for elastic scattering in
Ref.~\cite{HeoHagino2025}.

\section{Discussion}
\label{sec:discussion}

The Fourier image itself is not a new observable, but it is another representation
of the calculated complex scattering amplitude.
Nevertheless, the diagonal overlap and the phase interference
can answer several different questions.
The fractions $D_K$ 
describe the diagonal composition at each position on the screen, whereas
the interference terms $\mathcal{I}_{KK'}$ describe the phase-dependent redistribution 
of the coherent intensity. A small net difference between
$\mathcal{I}_{\rm coh}$ and $\mathcal{I}_{\rm inc}$ therefore does not imply
that a single diagonal component dominates.

In the differential cross sections, adding the diagonal $K=\pm2$ contributions
to the dominant $K=0$ contribution
fills the deep minima of the $K=0$ component. The interference then further modifies
this diagonal sum. These two effects should be distinguished when
interpreting the less pronounced Airy-like pattern of the inelastic rainbow.
In the Fourier image, on the other hand, the diagonal images overlap with each other
near the main maximum,
and the interference terms show how the relative phases of the subamplitudes redistribute the intensity.

The diagonal components should be interpreted with care. The quantities
$\sum_M|f_{MK}|^2$ and
$\sum_M|\Psi_{MK}(X,Y)|^2$ are well defined for the chosen $K$
decomposition, but those diagonal components are not measured separately.
Because of destructive
interference, a diagonal maximum can be higher than the coherent result. On the
other hand, even an amplitude with a small diagonal intensity can change the shape of a minimum
through its phase. The interference terms are therefore essential for
understanding the full image.

Previous analyses of the differential cross sections 
found that the $K=0$ diagonal
contribution often gives the strongest Airy shoulder in the refractive region
\cite{Phuc2021,Phuc2024}. The present result does not contradict this
observation. Because the finite-angle transform superposes the complex
amplitudes over the lens interval and retains their interference terms, the largest
diagonal contribution need not correspond to a unique image maximum.

With the common lens in Fig.~\ref{fig:elastic-image}, the inelastic $K=0$
image somewhat differs from the elastic image. Their difference alone therefore
does not identify an effect of $K$ mixing. The changes due to the other
$K$ components are instead shown in Fig.~\ref{fig:image-y0}: adding the
$K=\pm2$ diagonal intensities gives the diagonal $K$ sum, and including
the interference terms gives the coherent image.

\section{Summary}
\label{sec:summary}

We have applied the finite-angle Fourier imaging technique to the coupled-channels
amplitude for ${}^{16}\mathrm{O}+{}^{12}\mathrm{C}(2_1^+)$ scattering at
$E_{\rm lab}=200$ MeV. By separating the different $K=L'-L=-2,0,+2$ amplitudes, where $L$ and $L'$
are the initial and the final orbital angular momenta, respectively, and
their interference terms, we have successfully distinguished the overlap of the
individual component images from the redistribution of intensity due to
their relative phases.
For the reference lens, we have found that the $K=0$ component gives the largest individual
intensity at the main maximum, with appreciable contributions from the
other components as well. We have shown that interference reduces the
local diagonal sum by about
$1\%$ at this maximum, while it enhances that sum by about $35\%$ at the
positive-$X$ secondary maximum. The Fourier imaging therefore provides a
quantitative view of where the components overlap and how their relative
phases modify the image. This complements the
phenomenon of the less pronounced Airy structure in inelastic scattering observed in 
differential cross sections.


The present calculations can be extended in several ways. First, in this paper
we considered excitations only to
the $2_1^+$ state and with a single incident energy at
$E_{\rm lab}=200$ MeV. It will be interesting to apply the method to the
other measured energies and also to inelastic scattering to other excited states.
Second, the present CC model omitted $\alpha$ transfer and other reaction channels. Their
effect on the present images has yet to be quantified.
Third, the image defined by Eq.~\eqref{eq:image} depends on the lens
parameters. In this connection, Appendix~\ref{app:aperture} shows that the diagonal fractions,
the position of the coherent peak, and the interference terms between different
$K$ components vary across the examined angular windows. 
It is therefore difficult at this moment to infer a lens-independent $K$ composition
or an optimal separation angle. We leave these for future investigations.

\raggedbottom
\begin{samepage}
\section*{Acknowledgments}
K.~Heo and M.-K.~Cheoun acknowledge support from the
National Research Foundation of Korea (NRF)
under Grant No. RS-2024-00460031. 
M.-K.~Cheoun was also supported by the NRF Basic Science Research Program under Grant Nos. RS-2021-NR060129 and RS-2025-16071941. N.~H.~Phuc and N.~T.~T.~Phuc acknowledge support from the National Foundation for Science and Technology
Development of Vietnam (NAFOSTED Project No. 103.04-2025.06).
The work of K.~Hagino was supported by JSPS KAKENHI Grant Numbers JP23K03414 and JP26K17162.

\end{samepage}

\begin{samepage}
\section*{Data availability}

The numerical amplitudes, calculation inputs and outputs,  and
data tables that support this study are
available from the corresponding author upon reasonable request.

\end{samepage}

\appendix

\section{Dependence of the \texorpdfstring{$K$}{K}-component overlap on the \texorpdfstring{lens parameters}{lens parameters}}
\label{app:aperture}

In this Appendix, we investigate the sensitivity of the Fourier image to a setup of the lens, that is, the
parameters for the Fourier image. To this end,
we keep the
CC amplitudes at $E_{\rm lab}=200$ MeV ($E_{\rm c.m.}=85.7$ MeV) used in the main text and
recompute the Fourier transform with several parameters.
For this purpose, starting from the reference lens,
$\,\allowbreak\theta_0=62^\circ$ and $\Delta\theta=\Delta\phi=8^\circ$, we vary the lens
center, the polar half-aperture, and the azimuthal half-aperture separately.

For a direct comparison of the spatial overlap of the diagonal profiles for each $K$ component, let us introduce
the quantity $S_{\min}^{(g)}$ defined by
\begin{equation}
 S_{\min}^{(g)}=\min_{K<K'}
 \frac{2|X_K-X_{K'}|}{w_K+w_{K'}},
 \label{eq:aperture-separation}
\end{equation}
where $X_K$ is the position of the global maximum of the diagonal $K$ profile
on $Y=0$, and $w_K$ is the full width at half maximum of the
corresponding peak.  This quantity is used only to compare the calculated
profiles and is not a universal resolution criterion.  
Notice that the quantities $D_{\max}$ and $N_{\rm eff}$ characterize the local
composition at the  main maximum of the coherent image, whereas the quantity $S_{\min}^{(g)}$
characterizes the spatial overlap of the diagonal profiles. Thus, a
large $D_{\max}$ does not by itself imply spatial separation.
 
\begin{table}[h]
\caption{Ranges of $D_{\max}$, $N_{\rm eff}$, and $S_{\min}^{(g)}$
when one lens parameter is varied at $E_{\rm lab}=200$ MeV
($E_{\rm c.m.}=85.7$ MeV) 
with the other parameters fixed at their reference values.
$D_{\max}$ and $N_{\rm eff}$ are evaluated at the main maximum of the
coherent image. $S_{\min}^{(g)}$ is calculated from the positions and full
widths at half maximum of the diagonal peaks.}
\label{tab:aperture}
\begin{ruledtabular}
\footnotesize
\setlength{\tabcolsep}{1.1pt}
\begin{tabular}{lcccc}
Variation & Values (deg) & $D_{\max}$ & $N_{\rm eff}$ & $S_{\min}^{(g)}$ \\
\noalign{\vskip 2.5pt}\hline\noalign{\vskip 0.5pt}
Center $\theta_0$ & $58,62,66$
& 0.685--0.749
& 1.63--1.83 & 0.060--0.350 \\
\shortstack[l]{Polar \\half-aperture $\Delta\theta$} & $6,8,12,16,20$
& 0.594--0.816
& 1.43--2.14 & 0.235--0.357 \\
\shortstack[l]{Azimuthal \\half-aperture $\Delta\phi$} & $6,8,12,16$
& 0.676--0.686
& 1.82--1.85 & 0.349--0.350 \\
\end{tabular}
\end{ruledtabular}
\end{table}

Table~\ref{tab:aperture} summarizes both the local composition at
the main maximum and the spatial overlap of the diagonal profiles for the
three independent lens variations.
Notice that Figure~\ref{fig:aperture-profiles} shows representative coherent and
diagonal profiles for changes in $\theta_0$ and $\Delta\theta$.
The quantity $S_{\min}^{(g)}$ changes in the range of 0.235--0.357
when $\Delta\theta$ is varied, and in the range of
$0.060$--$0.350$ when $\theta_0$ is varied.  At least one pair of profiles  overlaps strongly
in every case  according to this measure.  The largest
$D_{\max}=\,0.816$ occurs at $\,\allowbreak\Delta\theta=16^\circ$, whereas the largest
$S_{\min}^{(g)}=\,0.357$ occurs at $\,\allowbreak\Delta\theta=12^\circ$. 
No lens in these separate parameter scans maximizes both the quantities.
For the lenses in Table~\ref{tab:aperture}, the global diagonal maxima
coincide with the peaks, which are followed continuously as the lens parameters
are varied from their reference values.

We find that
varying $\Delta\phi$ leaves $S_{\min}^{(g)}$ close to $0.35$.
We have checked this weak dependence by refining the profile spacing
to $\Delta X=0.0125$ fm, the polar quadrature to 961 points,
and by using scattering amplitudes obtained with $\Delta r=0.01$ fm.
At each azimuthal half-aperture, the change in $S_{\min}^{(g)}$ from the
reference calculation was below $1.3\times10^{-5}$ in these tests.
Increasing $\Delta\phi$ from $6^\circ$ to $16^\circ$
reduces the full width at half maximum in the $Y$ direction from 5.19 to 2.06 fm, while $D_{\max}$ and
$N_{\rm eff}$ change only by a little amount.  Repeating the reference calculation at
$\phi_0=30^\circ$ and $60^\circ$ leaves the image and interference profiles
unchanged to numerical precision, as expected because the azimuthal shift
introduces only a common phase factor for each $M$.

As a broader check, we also survey 130 rectangular lenses with
$40^\circ\leq\theta_0\leq90^\circ$ in $2^\circ$ steps and
$\Delta\theta=\Delta\phi\in\{4^\circ,6^\circ,8^\circ,10^\circ,12^\circ\}$.  This
scan leads to $D_{\max}=\,0.455\text{--}0.906$ and $N_{\rm eff}=\,1.21\text{--}2.59$.
The largest $D_{\max}$ in the scan occurs at
$(\theta_0,\Delta\theta,\Delta\phi)=\,(88^\circ,10^\circ,10^\circ)$.
Here the coherent peak intensity is 0.329 of its value for the reference lens.
The two half-apertures vary together in this scan. Since $D_{\max}$ measures
the diagonal composition at one position, these results therefore do not
determine an optimal angle for spatial separation.

We notice that none of the lenses in the separate parameter scans leads to
three mutually separated
peaks according to the measure in Eq.~\eqref{eq:aperture-separation} or supports a unique
assignment of the main maximum of the coherent image to a single $K$ component, at least
for 
the present energy, the fixed CC
amplitudes, and the angular intervals considered here.

\interlinepenalty=10000

\end{document}